\PassOptionsToPackage{hyperfootnotes=false}{hyperref}
\documentclass[a4paper,fleqn]{cas-dc}
\usepackage[numbers,sort&compress]{natbib}
\usepackage{lmodern,bm}
\graphicspath{{figures/}{./}}
\newif\ifrevision
\revisionfalse
\makeatletter
\let\regularurlcolor\@urlcolor
\let\regularlinkcolor\@linkcolor
\let\regularcitecolor\@citecolor
\newcommand{\revink}{\ifrevision\color{red}\def\@linkcolor{red}\def\@citecolor{red}\def\@urlcolor{red}\fi}
\newcommand{\restoreink}{\ifrevision\color{black}\let\@linkcolor\regularlinkcolor\let\@citecolor\regularcitecolor\let\@urlcolor\regularurlcolor\fi}
\makeatother
\DeclareRobustCommand{\rev}[1]{{\revink#1}}
\newcommand{\revlabel}{\ifrevision\colorlet{scolor}{red}\fi}

\newcommand{\dd}{\mathrm d}
\newcommand{\Tc}{T_{\mathrm c}}
\newcommand{\aF}{\alpha^{2}F}
\newcommand{\onlinecite}[1]{\citenum{#1}}
\newcommand{\targetjournal}{Physica C: Superconductivity and its Applications}
\hypersetup{pdftitle={Effects of one-dimensional sinusoidal surface corrugation on electron--phonon pairing in superconducting metal films},pdfauthor={Vassilios Yannopapas}}
\ExplSyntaxOn
\RenewDocumentCommand \firstname {} 
{ \textcolor{black}{\seq_use:Nn \l_stm_au_seq { ~ }} }
\cs_set:Npn \__first_footerline:
{\group_begin:\small\sffamily\__short_authors: :~
 {\rmfamily\itshape Preprint~submitted~to~\targetjournal}\group_end:}
\ExplSyntaxOff
\begin{document}
\let\printorcid\relax
\shorttitle{Corrugated superconducting metal films}
\shortauthors{V. Yannopapas}
\title[mode=title]{Effects of one-dimensional sinusoidal surface corrugation on electron--phonon pairing in superconducting metal films}
\author[1]{Vassilios Yannopapas}
\cormark[1]
\ead{vyannop@mail.ntua.gr}
\affiliation[1]{organization={Department of Physics, School of Applied Mathematical and Physical Sciences, National Technical University of Athens},addressline={Zografou Campus},city={Athens},postcode={157 80},country={Greece}}
\cortext[1]{Corresponding author}
\begin{abstract}
We investigate geometric control of electron--phonon pairing in superconducting metal slabs with a sinusoidally corrugated free surface. We calculate vector elastic Bloch modes and their deformation-potential coupling for various surface periods and groove depths at fixed mean thickness. The resulting acoustic spectral changes are incorporated into eight reference spectra constructed from literature values, and the transition temperatures are calculated from the linearized Eliashberg equations. Corrugation increases the integrated projected acoustic spectral weight by 36\% in a representative geometry and produces relative transition-temperature enhancements of up to 115 parts per million within the adopted thickness and curvature limits. The dependence on period and depth identifies how changes in the phonon spectrum affect pairing. A continuous metallic layer remains beneath the grooves, allowing the surface shape to be varied at fixed metal volume. These results show how smooth surface corrugation can tune the phonons involved in superconducting pairing and provide guidance for choosing the period and groove depth in patterned metal films.
\end{abstract}
\ExplSyntaxOn
\box_set_wd:Nn \g_stm_key_box {0pt}
\bool_gset_true:N \g_stm_nologo_bool
\ExplSyntaxOff
\maketitle
\hypersetup{pdfsubject={Regular Paper for \targetjournal},pdfauthor={Vassilios Yannopapas}}

\section{Introduction}
Changing the geometry of a material provides several ways to control its vibrations and thermal transport. Periodic nanostructures and local resonances modify the phonon modes that carry heat \cite{Yu2010,Luckyanova2012,Ravichandran2014,Zen2014,Davis2014,Maire2017}, while phononic structures can guide and focus ballistic phonons or produce stop bands \cite{Anufriev2017,Florez2022}. Their thermal transport properties depend on the relative importance of interference and boundary scattering \cite{Alaie2015,Lee2017}. Thermal metamaterials also allow heat flow to be redirected, cloaked, switched, or rectified \cite{Narayana2012,Schittny2013,Han2014,Li2015,Li2019,Sha2021,Qiu2025}.

Controlling vibrations is also relevant to superconducting metals because phonons mediate electronic pairing. Observations of enhanced transition temperatures in thin and granular films \cite{Abeles1966,Cohen1968,Strongin1968} have motivated studies of phonon softening, confinement, and engineered granularity \cite{Prischepa2023,Ummarino2025,Mayoh2014,Grankin2026}. The pairing interaction depends on the Eliashberg function, which includes the coupling of phonons to electrons, rather than on the phonon density of states alone \cite{Eliashberg1960,Giustino2017}. Mohammadi-Arzanagh \textit{et al.} studied the effect of periodic perforations on electron--phonon pairing in aluminum films \cite{Mohammadi2025}.

Here we consider a film with a smooth, one-dimensional corrugation of its upper surface and continuous metal beneath every groove. Surface phononic gratings provide a related example of geometric control of elastic modes \cite{Graczykowski2014}. We calculate vector elastic modes and their deformation-potential overlaps for different periods and groove depths at fixed mean thickness. We then use eight reference spectra based on literature parameters to compare the pairing response to the same calculated acoustic changes. Varying the period and depth identifies the geometries with the largest pairing response and relates the changes in transition temperature to the energies and electron--phonon coupling of the modified modes.

\section{Corrugated slab and Eliashberg spectral function}
\begin{figure}[pos=t]
\includegraphics[width=\columnwidth]{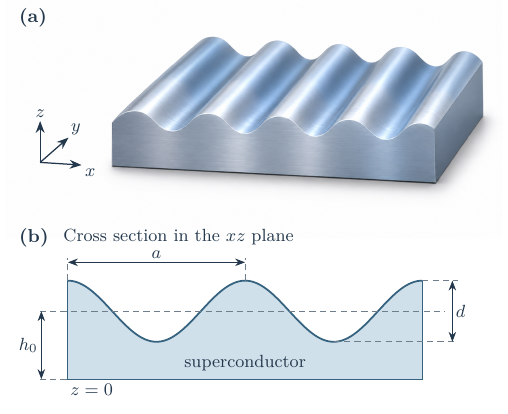}
\caption{(a) Corrugated superconducting slab, with $x$ across the grooves, $y$ along them, and $z$ normal to the flat lower face. (b) Cross section of the profile in Eq.~\eqref{eq:height}, showing the period $a$, mean thickness $h_0$ (dashed line), and full crest-to-trough depth $d=2\eta h_0$. Metal remains continuous beneath every trough, and the lower surface is $z=0$.}
\label{fig:slab}
\end{figure}

The free-standing slab is uniform along $y$, has a flat lower face at $z=0$, and occupies $0<z<h(x)$, with
\begin{equation}
 h(x)=h_0[1+\eta\cos(2\pi x/a)],\qquad 0\leq\eta<1.
 \label{eq:height}
\end{equation}
Here $a$ is the surface period, $h_0$ is the mean thickness, and $\eta$ determines the crest-to-trough depth $d=2\eta h_0$. Figure~\ref{fig:slab} shows the geometry. The metal volume per projected area is $h_0$ for every depth, so we compare each corrugated slab with a flat slab of the same thickness and volume. We use $h_0=8\,\mathrm{nm}$, seven periods between 20 and $160\,\mathrm{nm}$, and five depths between zero and $9.6\,\mathrm{nm}$. For comparisons of possible designs, we retain geometries only when the minimum thickness $h_0(1-\eta)$ and minimum curvature radius $a^2/(4\pi^2\eta h_0)$ are both at least $3\,\mathrm{nm}$. We impose these lower limits to remain within the regime where continuum elasticity is expected to apply. The Supplemental Material gives the full set of geometries, including those excluded by these limits.

Following the elasticity and deformation-potential treatment in Ref.~\onlinecite{Mohammadi2025}, we solve the vector elastic Bloch problem for an isotropic slab with zero surface traction. The periodic displacement amplitude $\bm e_{\nu\bm q}(x,z)$ describes branch $\nu$, with phonon energy $E_{\nu\bm q}$ and in-plane wave vector $\bm q=(q_x,q_y)$. Its squared magnitude, averaged over the cell, is normalized to unity. The Brillouin zone of the one-dimensional corrugation restricts $q_x$ to $[-\pi/a,\pi/a]$, while $q_y$ remains continuous. All eight comparisons use the same elastic parameters: transverse sound speed $c_T=3000\,\mathrm{m\,s^{-1}}$ and longitudinal sound speed $c_L=2c_T$.

The deformation potential couples to the dilation of a mode, which is determined by the divergence of its displacement. We prescribe the transverse electronic probability density as $1/h(x)$. Averaging the dilation with this density and taking its Fourier components gives
\begin{equation}
 \alpha_{\nu\bm q}(G)=\frac1a\int_0^a\!\dd x\,\frac{e^{-iGx}}{h(x)}
 \int_0^{h(x)}\!\dd z\,\nabla_{\bm q}\!\cdot\bm e_{\nu\bm q},
 \label{eq:s}
\end{equation}
where $G=2\pi j/a$, $j\in\mathbb Z$, and $\nabla_{\bm q}=(\partial_x+iq_x,iq_y,\partial_z)$. This coefficient is the analogue of the dilation Fourier coefficient in Ref.~\onlinecite{Mohammadi2025}, after averaging through the slab thickness. For the effective electronic model with a circular Fermi line, averaging the squared electron--phonon matrix element over electronic states gives the projected Eliashberg spectral function,
\begin{align}
 \aF_{\rm proj}(E)={}&\frac{\Xi^2\hbar^2}{2\rho h_0}
 \sum_{\nu,G}\int_{-\pi/a}^{\pi/a}\frac{\dd q_x}{2\pi}
 \int_{-\infty}^{\infty}\frac{\dd q_y}{2\pi}\nonumber\\
 &\times\frac{|\alpha_{\nu\bm q}(G)|^2J(|\bm Q|)}{E_{\nu\bm q}}
 \delta(E-E_{\nu\bm q}),
 \label{eq:aFprojected}
\end{align}
Here $\Xi$ is the deformation-potential constant, $\rho$ is the mass density, and $\bm Q=(q_x+G,q_y)$ is the electronic momentum transfer. The normalized joint density of states on the Fermi line, $J(Q)$, has the same momentum dependence as the Fermi-surface factor in Ref.~\onlinecite{Mohammadi2025}. We write all spectral integrals in terms of phonon energy $E$. The Supplemental Material gives the transverse projection, normalization, explicit expression for $J$, and numerical evaluation of Eqs.~\eqref{eq:s} and \eqref{eq:aFprojected}.

We evaluate Eq.~\eqref{eq:aFprojected} for each corrugated slab and its flat counterpart. Their ratio, $R_{a,\eta}(E)$, is independent of the common absolute coupling scale. To calculate the effect of the resolved acoustic changes on pairing, we assume
\begin{equation}
 \aF_{a,\eta}(E)=\alpha_0^2F(E)
 \{1+W(Ea/\hbar c_T)[R_{a,\eta}(E)-1]\}.
 \label{eq:matching}
\end{equation}
The reference spectrum $\alpha_0^2F(E)$ is constructed to reproduce a literature value of the coupling $\lambda_{\rm ref}$ and logarithmic phonon energy $E_{\log,\rm ref}$. The smooth window function $W$ applies the calculated relative change only over $0.5<Ea/\hbar c_T<7.5$, with unit weight in the central interval. Outside this range, the reference spectrum is unchanged. Equation~\eqref{eq:matching} thus isolates the contribution of the resolved acoustic modes. The reference spectrum $\alpha_0^2F(E)$ and window function $W(Ea/\hbar c_T)$ are specified in the Supplemental Material.

The coupling constant and logarithmic phonon energy are obtained from the standard moments of the Eliashberg function \cite{AllenDynes1975},
\begin{align}
 \lambda&=2\int_0^\infty\frac{\aF(E)}{E}\dd E,\nonumber\\
 \ln E_{\log}&=\frac2\lambda\int_0^\infty\frac{\aF(E)}{E}\ln E\,\dd E.
 \label{eq:moments}
\end{align}
We calculate $\Tc$ by solving the linearized isotropic Eliashberg equations \cite{Eliashberg1960,Bergmann1973,AllenDynes1975}. Their frequency-dependent interaction kernel is
\begin{equation}
 \lambda_l(T)=2\int_0^\infty\frac{E\aF(E)}{E^2+(2\pi k_BT l)^2}\dd E.
 \label{eq:kernel}
\end{equation}
Here $k_B$ is Boltzmann's constant and $l$ is an integer Matsubara-frequency difference. For each reference spectrum, the Coulomb parameter is fitted to reproduce the flat-film transition temperature. It is then kept at the same physical energy scale when the geometry is changed. \rev{We denote the flat-film value by $T_{\mathrm{c}0}$ and define $\Delta\Tc=\Tc(a,d)-T_{\mathrm{c}0}$. Table~\ref{tab:materials} gives the fitted Coulomb parameter $\mu_N$ at the cutoff $E_N=2N\pi k_BT_{\mathrm{c}0}$ for $N$ positive Matsubara frequencies. The highest retained Matsubara energy lies half a grid spacing below $E_N$ (Table~S3).} We therefore retain the mode-overlap treatment of Ref.~\onlinecite{Mohammadi2025}, but calculate the transition from the critical eigenvalue instead of using its McMillan estimate. The Supplemental Material gives the linearized equations, frequency-cutoff convention, and checks using direct solutions for the transition temperature.

\section{Results}
\subsection{Changes in the acoustic spectrum}
\begin{figure*}[pos=t]
\includegraphics[width=\textwidth]{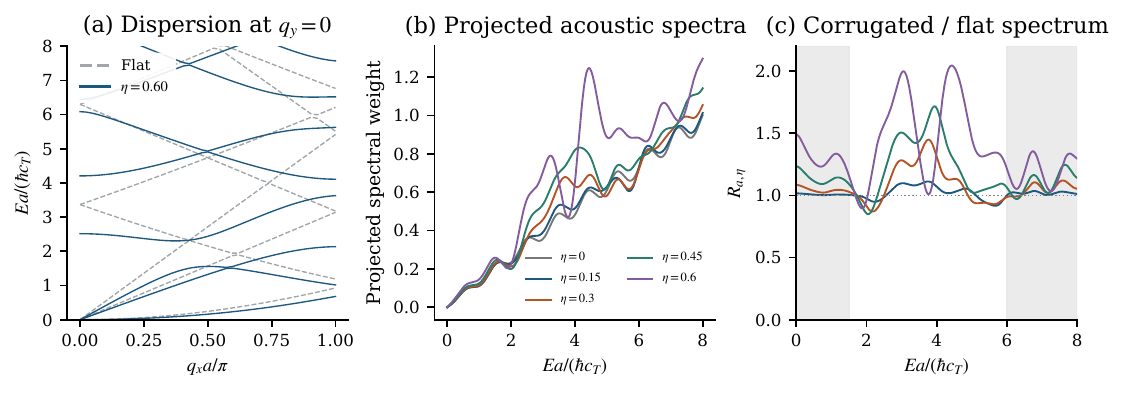}
\caption{Calculated acoustic modes and electron--phonon spectra for $a=40\,\mathrm{nm}$ and $h_0=8\,\mathrm{nm}$. (a) Elastic dispersion at $q_y=0$ for flat and corrugated slabs. (b) Projected electron--phonon spectra for several depths, divided by the same flat-spectrum normalization factor. (c) Ratios of corrugated to flat spectra. The window function reduces the contribution from the gray regions to the pairing calculation. Panels (b) and (c) include the dilation overlaps and integration over propagation directions, as required for the electron--phonon spectrum.}
\label{fig:spectra}
\end{figure*}

Figure~\ref{fig:spectra}(a) shows how corrugation changes the elastic dispersion along one propagation direction. The effect on pairing also depends on the dilation overlaps in Eq.~\eqref{eq:s}: modes with similar displacement amplitudes can couple differently to electrons if their compressional components differ. The spectra and ratios in Figs.~\ref{fig:spectra}(b) and \ref{fig:spectra}(c) include the continuous range of $q_y$ and all three displacement components. A stop band along one direction therefore need not remain a gap after integration over propagation directions.

For $a=40\,\mathrm{nm}$ and $\eta=0.60$, the integrated projected spectral weight over $0<Ea/\hbar c_T<8$ is approximately 36\% larger than for the flat slab. Independent mesh and momentum refinements preserve this increase. The corresponding change in $\lambda$ is determined by the inverse-energy weight in Eq.~\eqref{eq:moments} and the acoustic interval in Eq.~\eqref{eq:matching}. We use these spectra to calculate how pairing depends on period and groove depth.

\subsection{Period, depth, and superconducting response}
Table~\ref{tab:materials} lists the literature values used for Al, Pb, Nb, Ta, V, Mo, Sn, and In \cite{Savrasov1996,AllenDynes1975}. Each row is used to construct a reference spectrum whose pairing response is calculated for the same change in the elastic modes. Using the same elastic parameters allows us to compare how the reference coupling constant, logarithmic phonon energy, and transition temperature affect this response.

\begin{table}[pos=b]
\centering
\revlabel
\caption{\rev{Reference parameters and Coulomb fits. The first three numerical columns give literature values ($E_{\log,\rm ref}/k_B$ and $T_{\mathrm{c}0}$ in K). The next two give $\mu_N$ and the cutoff $E_N$ in meV. S denotes Ref.~\onlinecite{Savrasov1996} and A denotes Ref.~\onlinecite{AllenDynes1975}.}}
\label{tab:materials}
\small\setlength{\tabcolsep}{3.4pt}
\begin{tabular*}{\columnwidth}{@{\extracolsep{\fill}}lrrrrrl@{}}
\toprule
Metal & $\lambda_{\rm ref}$ & $E_{\log,\rm ref}/k_B$ & $T_{\mathrm{c}0}$ & $\mu_N$ & $E_N$ & Source\\
\midrule
Al & 0.440 & 270 & 1.18 & 0.16095 & 307.31 & S \\
Pb & 1.680 & 65 & 7.19 & 0.54621 & 373.73 & S \\
Nb & 1.260 & 185 & 9.25 & 0.86099 & 480.80 & S \\
Ta & 0.860 & 160 & 4.47 & 0.33901 & 232.34 & S \\
V & 1.190 & 245 & 5.40 & 1.17822 & 280.68 & S \\
Mo & 0.420 & 280 & 0.92 & 0.16157 & 318.30 & S \\
Sn & 0.720 & 99 & 3.75 & 0.13186 & 194.92 & A \\
In & 0.805 & 68 & 3.40 & 0.13118 & 176.73 & A \\
\bottomrule

\end{tabular*}
\end{table}

\begin{figure*}[pos=t]
\includegraphics[width=\textwidth]{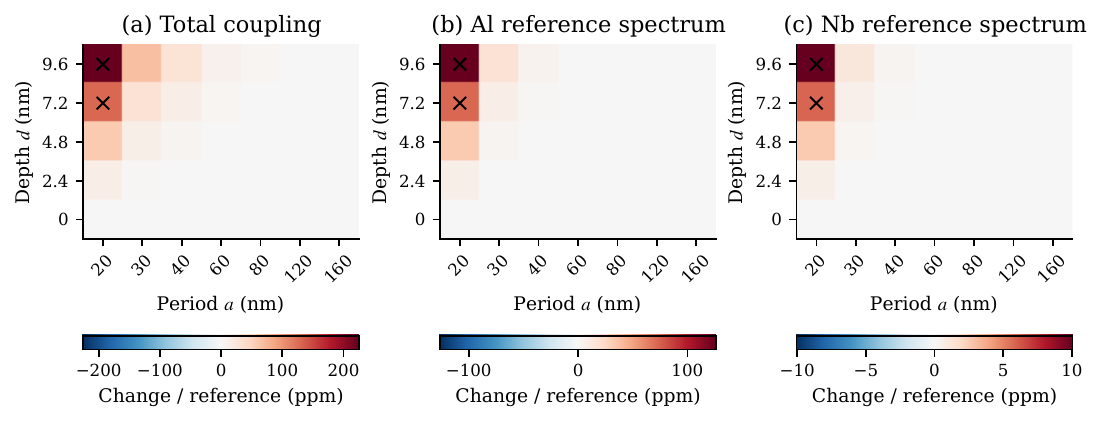}
\revlabel
\caption{\rev{Dependence on period and groove depth calculated with the acoustic correction in Eq.~\eqref{eq:matching}. (a) Relative change $\delta\lambda/\lambda_{\rm ref}$ for the Al reference spectrum. (b),(c) Relative transition-temperature shifts $\Delta\Tc/T_{\mathrm{c}0}$ for Al and Nb. Values are in parts per million (ppm). Crosses mark geometries outside the chosen curvature limit.}}
\label{fig:maps}
\end{figure*}

Figure~\ref{fig:maps} shows the dependence on period and groove depth. Changes in the total coupling and in the transition temperature differ because the pairing response depends on the reference spectrum and transition temperature $\Tc$, even when the same relative acoustic change is applied. The calculation includes 280 combinations of reference spectrum and geometry. Points outside the chosen curvature limit are shown, but are excluded when identifying the largest shift.

\rev{The same low-energy modes that increase $\lambda$ can lower the logarithmic average frequency $\omega_{\log}=E_{\log}/\hbar$. In Eq.~\eqref{eq:moments}, they give greater weight to energies below $E_{\log,\rm ref}$. For Al at $d=4.8\,\mathrm{nm}$, the relative change in $\omega_{\log}$ is $-223$ ppm at $a=20\,\mathrm{nm}$ and $-26$ ppm at $40\,\mathrm{nm}$. At $a=20\,\mathrm{nm}$, halving the depth to $2.4\,\mathrm{nm}$ reduces the magnitude to $54$ ppm. Figure~S3 shows the period and depth dependence for Al, Nb and In. For all eight cases in Table~\ref{tab:results}, $\Tc$ increases even though $\omega_{\log}$ decreases. The transition depends on the full kernel in Eq.~\eqref{eq:kernel}.}

\begin{table}[pos=t]
\centering
\revlabel
\caption{\rev{Largest calculated transition-temperature shifts within the chosen limits and the corresponding changes in coupling and logarithmic phonon energy. All rows use $a=20\,\mathrm{nm}$ and $d=4.8\,\mathrm{nm}$. Relative changes are in ppm and $\Delta\Tc$ is in mK.}}
\label{tab:results}
\small\setlength{\tabcolsep}{3pt}
\begin{tabular*}{\columnwidth}{@{\extracolsep{\fill}}lrrrr@{}}
\toprule
Metal & $\delta\lambda/\lambda_{\rm ref}$ & $\Delta E_{\log}/E_{\log,\rm ref}$ & $\Delta\Tc$ & $\Delta\Tc/T_{\mathrm{c}0}$\\
\midrule
Al & 58.73 & $-222.58$ & 0.0392 & 33.21 \\
Pb & 1013.37 & $-2392.71$ & 0.2432 & 33.82 \\
Nb & 125.10 & $-426.73$ & 0.0246 & 2.66 \\
Ta & 167.25 & $-546.18$ & 0.0607 & 13.59 \\
V & 71.33 & $-263.38$ & 0.0256 & 4.74 \\
Mo & 54.61 & $-208.95$ & 0.0379 & 41.17 \\
Sn & 436.84 & $-1216.25$ & 0.1657 & 44.20 \\
In & 925.93 & $-2228.31$ & 0.3904 & 114.82 \\
\bottomrule

\end{tabular*}
\end{table}

\begin{figure*}[pos=t]
\includegraphics[width=\textwidth]{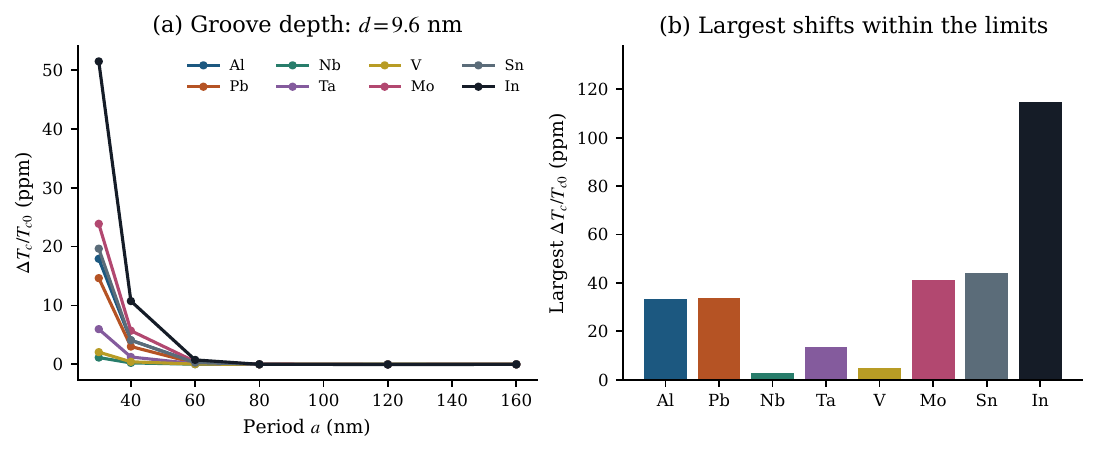}
\caption{Changes in transition temperature for eight reference spectra using the same elastic parameters. (a) Shifts versus period at $d=9.6\,\mathrm{nm}$, including only geometries within the chosen dimensional limits. (b) Largest shift within these limits for each reference spectrum. All bars correspond to $a=20\,\mathrm{nm}$ and $d=4.8\,\mathrm{nm}$. The bars compare how the reference spectra respond to the same changes in the acoustic modes.}
\label{fig:materials}
\end{figure*}

Figure~\ref{fig:materials} compares the changes in transition temperature for the eight reference spectra as the period is varied. At the largest fixed depth, the shifts for geometries within the chosen limits decrease rapidly with period, although the acoustic spectrum remains modified. Table~\ref{tab:results} and Fig.~\ref{fig:materials}(b) give the largest shifts among the sampled geometries that meet these limits. All occur at $a=20\,\mathrm{nm}$ and $d=4.8\,\mathrm{nm}$.

\subsection{\rev{Validation of the numerical approach}}
\rev{We first compared the flat-slab modes with the long-wavelength solutions for a free plate. At $qh_0=0.06$, the shear and extensional frequencies agree with the analytical limits to within $0.004\%$. The flexural frequency differs from the leading thin-plate expression by $0.40\%$. The magnitude of the thickness-averaged dilation for the extensional mode, divided by $q$, is $0.49987$, compared with the limiting value $1/2$ (Section~S6).}

\rev{For an independent test of the pairing calculation, we used a single Einstein phonon of energy $10\,\mathrm{meV}$ with $\lambda=1$ and zero Coulomb repulsion. Without fitting $\Tc$, we obtain $13.301\,\mathrm K$, in agreement with the $13.3\,\mathrm K$ reported by Marsiglio \cite{Marsiglio2020}. The flat-film temperatures in Table~\ref{tab:materials} are inputs to the Coulomb fits.}

Numerical refinements confirm the stability of the calculated response. At $a=40\,\mathrm{nm}$ and $\eta=0.60$, the shift for the Al reference spectrum changes by 2.20\% under mesh refinement and 0.85\% under momentum refinement. For 12 direct solutions for the transition temperature, the largest difference from the perturbative result is $1.6\times10^{-7}\,\mathrm K$. These checks verify the numerical evaluation of the linearized Eliashberg response. The Supplemental Material gives further convergence checks and shows the effects of changing the sound speed and the high-energy part of the reference spectrum.

\rev{We also solved for the transition directly for all eight entries in Table~\ref{tab:results}. For In, the shift is $114.80$ ppm, compared with $114.82$ ppm to first order. Refining the elastic mesh and the momentum grid separately changes the first-order result to $114.33$ and $116.15$ ppm, respectively (Table~S4). These tests assess the numerical accuracy within the acoustic model.}

\section{Discussion}
The results connect the redistribution of acoustic spectral weight to changes in superconducting pairing. In the representative geometry, the integrated projected acoustic weight increases by 36\%, showing that smooth surface corrugation substantially modifies the spectrum within the calculated energy interval. The largest relative increase in transition temperature among geometries within the chosen limits is approximately 115 ppm, or $0.0115\%$, for the In reference spectrum. Equations~\eqref{eq:moments} and \eqref{eq:kernel} show how the magnitude and energy distribution of the spectral change determine its effect on pairing. This distinction provides a criterion for choosing geometries that modify modes in the energy range where they contribute most effectively to the transition.

The decreasing effect at long periods follows from the Eliashberg equations. When phonon energies are well below $2\pi k_B\Tc$, a change in the spectrum mainly affects the static term, $l=0$, in Eq.~\eqref{eq:kernel}. This contribution cancels between the pairing and normal-state mass-renormalization terms in the linearized equations. The remaining terms, with $l\ne0$, weight the spectral change by phonon energy and thus reduce the effect of very soft modes. An increase in the inverse-energy moment $\lambda$ in Eq.~\eqref{eq:moments} therefore need not produce a comparable increase in $\Tc$. The cancellation and its numerical implementation are given in the Supplemental Material.

\rev{Two effects account for the difference between In and Nb in Table~\ref{tab:results}. First, the fraction of the coupling carried by low-energy phonons is larger for In. For the reference spectrum $\alpha_0^2F(E)=\lambda_{\rm ref}(E/E_D)^2$ below $E_D=\sqrt{e}\,E_{\log,\rm ref}$, Eq.~\eqref{eq:matching} gives $\delta\lambda/\lambda_{\rm ref}\propto E_D^{-2}$ at fixed geometry [Eq.~(S26)]. Hence the relative coupling change is $(185/68)^2=7.40$ times larger for In than for Nb.}

\rev{Second, the same phonon energies contribute more strongly to the frequency-dependent pairing kernel for In. At $a=20\,\mathrm{nm}$, the upper edge of the acoustic window is $0.740\,\mathrm{meV}$, or $0.402$ times $2\pi k_BT_{\mathrm{c}0}$ for In and only $0.148$ times this energy for Nb. For $d=4.8\,\mathrm{nm}$, the ratio $\delta\lambda_1/\delta\lambda_0$ of the first nonstatic to the static kernel change in Eq.~\eqref{eq:kernel} is $0.0803$ for In and $0.0118$ for Nb. The static contribution cancels, leaving the stronger dynamic response for In. With all frequencies included, the relative shift is about 43 times larger for In than for Nb. This comparison concerns the reference spectra under a common elastic perturbation.}

A geometry must therefore place the spectral changes in an energy range that affects pairing while also satisfying the dimensional limits of the continuum model. The first changes due to Bragg scattering occur at an energy of order $\pi\hbar c/a$, where $c$ is the sound speed of the relevant branch. Reducing the period can move this energy toward the range of several $k_B\Tc$ where the transition is more sensitive to spectral changes \cite{Bergmann1973}, but it also reduces the minimum curvature radius quadratically. Increasing the groove depth changes strain localization and the overlap in Eq.~\eqref{eq:s}, while reducing the metal thickness beneath the troughs. The largest calculated shifts at $a=20\,\mathrm{nm}$ and $d=4.8\,\mathrm{nm}$ occur within the sampled geometries and chosen limits. This result demonstrates why period and depth must be considered together when selecting a geometry that enhances the pairing response.

The results quantify the acoustic contribution for the reference spectra constructed from Table~\ref{tab:materials}. In Eq.~\eqref{eq:matching}, the uncalculated short-wavelength part of the spectrum is held unchanged, and the comparisons use common elastic parameters. Mohammadi-Arzanagh \textit{et al.} predict percent-level increases for selected aluminum geometries, with an important contribution from their extrapolated high-energy spectrum \cite{Mohammadi2025}; quantitative comparison therefore depends on the spectral assumptions as well as on geometry. Boundary corrections for perforated or chaotic structures \cite{Mohammadi2025,Grankin2026} require a calculation of the short-wavelength modes and electron--phonon matrix elements before they can be applied to a smooth grating. Predictions for a particular metal also require its stiffness tensor, confined electronic states, and screened matrix elements \cite{Savrasov1996,Giustino2017}, since two spectral moments do not determine the full microscopic spectrum. The Supplemental Material illustrates the effect of an imposed high-energy change in the reference spectrum on the transition.

\rev{An experimental example of the sensitivity of superconductivity to film thickness is provided by Yeh \textit{et al.} \cite{Yeh2023}. They found $\Tc=2.4\,\mathrm K$ for a $3.5\,\mathrm{nm}$ Al film grown on GaAs, twice the bulk value, and discussed the role of surface phonon softening. Changing the thickness of a supported film also changes the confinement and the relative importance of its interfaces. The measurement therefore cannot isolate the contribution of corrugation at fixed mean thickness in a free-standing slab.}

Corrugation allows the surface shape to be varied while retaining continuous metal below every trough. The depth can be changed at fixed mean volume without introducing through-holes, so comparisons can isolate the effect of boundary shape from a change in metal volume. Whether this improves fabrication, critical current, or device thermal performance requires a separate assessment. Both the present study and thermal-management approaches modify vibrational modes through geometry, but heat transport also depends on phonon propagation and scattering \cite{Zen2014,Qiu2025}. A transport calculation with appropriate interfaces and scattering mechanisms would be needed to determine whether a geometry that favors pairing also improves heat removal or thermal isolation.

The calculated $\Tc$ is a mean-field pairing transition temperature. Surface oxidation, disorder, substrate clamping, residual stress, and phase stiffness can affect an experimentally observed transition through mechanisms omitted from the free-standing model. Phonon trapping can also change quasiparticle recombination without a corresponding change in equilibrium pairing \cite{Rostem2018}. These effects must be distinguished when using the calculated dependence on period and depth to design an experiment.

\rev{The largest shift in Table~\ref{tab:results} is only $0.390\,\mathrm{mK}$. A differential measurement would require flat and patterned regions of equal mean thickness prepared in the same deposition, with comparable disorder, surface chemistry and strain. The same resistance criterion should be used to locate both transitions. A series of periods at fixed depth would test the predicted decrease with period, provided the uncertainty in the temperature difference and the variation between nominally identical films are small compared with the shift.}

\section{Conclusions}
Smooth sinusoidal surface corrugation provides geometric control of the acoustic electron--phonon spectrum in a superconducting slab while preserving continuous metal beneath the grooves. The calculated increases in transition temperature depend on period and groove depth through both the phonon energies and their dilation overlaps with the electronic states. Considering period, depth, remaining thickness, and curvature together provides a systematic basis for selecting geometries that enhance the pairing response. Future work can combine this treatment of pairing with material-specific electron--phonon calculations and simulations of thermal transport in the same geometries. Such studies would support the design of continuous superconducting films in which surface patterning controls both pairing and heat flow.

\section*{Data and code availability}
The data and code supporting the findings of this study are available from the author upon reasonable request.

\end{document}